# Rank Count, Placement and Decomposition: Strong Scaling of an Automotive RANS Case on the AMD EPYC 9655 Nodes of HoreKa 2

Gregor Olenik
*Chair of Computational Mathematics*
*Technical University of Munich*
Heilbronn, Germany
gregor.olenik@tum.de
ORCID: 0000-0002-0128-3933

***Abstract*—We report a strong-scaling and MPI rank-placement study of the OpenFOAM HPC Challenge `occDrivAer` external-aerodynamics case on HoreKa 2, a dual-socket AMD EPYC 9655 (Zen 5) system with 192 physical cores, 8 NUMA domains and 24 L3-cache slices per node. We benchmark OpenFOAM's `simpleFoam` under the OHC hardware-track rules, which fix the case and solver setup and leave only the execution configuration free. Our central finding is that under hardware-track rules *how many* ranks run on a node and *how* they are placed are the dominant tunable parameters: running fewer ranks and spreading them across all L3 slices yields 2.1–2.7× more throughput than packing every core at 32 nodes, and 1.3–1.4× more than 96 ranks per node packed by NUMA domain, partly due to better partition quality. In our 10-node sweeps, the best operating point leaves five of every eight cores per L3 slice idle yet outperforms full packing by 50% per node, with the lower rank count and the placement contributing roughly equal parts.**

**We further show that the throughput ceiling under hierarchical decomposition is largely a *decomposition* artefact: replacing the geometric hierarchical partitioner with a `multiLevel` graph partition (`scotch` per hardware tier) lets throughput rise monotonically up to a fully packed node, 74% above the best hierarchical result.**

**Finally, we compare strong scaling against NeoFOAM, a performance-portable hybrid MPI+OpenMP reimplementation, which performs comparably, within about 25%, to the best `simpleFoam` configuration under hardware-track rules across the mid-range and outperforms it by 1.31–1.33× at 128 nodes, where that `simpleFoam` configuration has reached its scaling limit. All measurements are reported in a hardware-agnostic throughput metric and placed against the time- and energy-to-solution Pareto front of the OpenFOAM HPC Challenge submission field. Because the `multiLevel` decomposition and NeoFOAM change the software rather than only its execution, we classify both as OHC software-track results.**

## I. Introduction

Computational fluid dynamics (CFD) is one of the largest consumers of HPC cycles: on the UK national service ARCHER2, for example, it is the second-largest research area after materials science, with 10.8% of 49.3 M node hours between December 2021 and January 2023 [1]. OpenFOAM [2] is among the most widely used open-source CFD codes in both academia and industry. Its finite-volume, MPI-parallel design scales to thousands of cores [3], but the parallel efficiency observed on a given machine depends strongly on choices that are orthogonal to the numerics, e.g. how the mesh is partitioned, how many MPI ranks are launched per node, and how those ranks are bound to the underlying cache and memory hierarchy. On modern many-core server processors these choices interact with a deep on-package topology of chiplets, NUMA domains and last-level-cache slices, and the naive default, one rank per physical core, might be sub-optimal.

The OpenFOAM HPC Challenge (OHC) [3] was established to compare CFD performance across systems on a common set of cases and a common throughput metric and to discuss performance optimisation techniques. Contributions are categorised into two tracks, the hardware track which collects benchmark results of contemporary HPC hardware without significantly changing the software or the case setup. Submissions to the software track are open to use modified case setups, such as different domain decompositions, linear solver setups or optimised software implementations. This paper contributes a detailed study of the OHC case, the `occDrivAer` static-mesh external-aerodynamics benchmark, on HoreKa 2, the 2026 AMD EPYC 9655 (Zen 5) partition of the HoreKa supercomputer at the Karlsruhe Institute of Technology. Throughout the manuscript, we refer to simulation runs which adhere to the rules of the OHC hardware track as hardware track results and software track results, respectively.

We make three contributions:

1) We show that the number of ranks per node and their *placement* are the dominant tunable parameters for this case at production scale, up to 128 nodes, under hardware-track submission rules. Lawenda et al. [4] report a related sensitivity for the smaller `motorBike` case on up to four nodes; here, 72 ranks per node spread over the L3 slices give 1.3–1.4× more throughput than 96 ranks per node packed by NUMA domain, partly due to better partition quality, and dramatically improve strong-scaling efficiency; at equal rank counts, the placement alone contributes up to 43% (Section IV).

2) We demonstrate that the throughput ceiling under geometric decomposition is substantially a partitioning problem: a `multiLevel scotch` decomposition lifts throughput 74% above the best hierarchical result, on fully packed nodes (Section V).
3) We benchmark NeoFOAM, a performance-portable hybrid MPI+OpenMP solver, against the best `simpleFoam` configuration under hardware-track rules, and show it performs comparably, within about 25%, across the mid-range and outperforms it at scale (Section VI).

The remainder of the paper is organised as follows. Section II reviews related work. Section III describes the machine, the solver and case setup, the automation scripts that produced every run, the throughput metric, and the decompositions and configurations compared throughout. Section IV isolates rank placement under hardware-track rules, working from NUMA to L3 granularity and ending in the strong-scaling curves. Section V holds placement and node count fixed and varies only the partitioning method, quantifying the throughput gain of a `multiLevel scotch` decomposition. Section VI benchmarks `neoSimpleFoam` against the best hardware-track `simpleFoam` configuration and sweeps its MPI/OpenMP split. Section VII places all configurations against the time- and energy-to-solution field of the OHC submission set, and Section VIII concludes.

## II. Related Work

**OpenFOAM on many-core CPUs.** The finite-volume kernels and sparse linear solvers of OpenFOAM have a low arithmetic intensity, so their performance on current CPUs is governed by the memory hierarchy rather than by the peak floating-point rate. Galeazzo et al. [5] study the superlinear strong-scaling speed-ups that OpenFOAM shows on current HPC architectures. Lawenda et al. [6] compare six AMD EPYC generations with L3 capacities from 256 MB to 1152 MB on two OpenFOAM cases and find throughput maxima at particular numbers of cells per process, which they relate to the L2 and L3 capacity and the memory-channel bandwidth. The OHC [3] collects such measurements across systems under common rules.

**Process placement.** Mapping MPI processes onto the hardware hierarchy is a long-standing topic. hwloc [7] exposes cores, caches and NUMA nodes as a portable hierarchy and provides the topology objects behind the `--map-by` options of Open MPI used in this work; TreeMatch [8] maps processes onto this hierarchy according to the communication pattern of the application. The chiplet design of AMD EPYC [9], in which every core-complex die carries its own L3 slice and connects to a central I/O die, makes the L3 slice a natural unit of placement. Closest to the present study, Lawenda et al. [4] measure 560 configurations of the OpenFOAM `motorBike` case on five Zen 4 and Zen 5 EPYC processors, including the EPYC 9655 used here, on up to four nodes. They find that filling every core of a CCX, the group of cores sharing one L3 slice, gives the shortest run time in only about a quarter of the cases, with half-populated CCXs best on small meshes, and that measured package power moves the energy optimum relative to TDP-based estimates. We complement this with a single production-size case, strong-scaled to 128 nodes under the OHC hardware-track rules, and with the interaction between rank placement and domain decomposition.

**Domain decomposition.** Multilevel graph partitioners such as METIS [10] and Scotch [11] minimise the edge cut by coarsening, partitioning and refining the cell-connectivity graph; Scotch can additionally map the partition onto a target architecture. OpenFOAM offers both geometric (`simple`, `hierarchical`) and graph-based (`scotch`, `metis`) methods, and a `multiLevel` method that applies a separate method at each level of a user-defined hierarchy, which we use to follow the hardware tiers of the node.

**Performance-portable CFD.** Efforts to move OpenFOAM beyond its MPI-only parallelism include delegating the linear solvers to external libraries, as in PETSc4FOAM [12], and re-implementing the solver core on performance-portability layers, as in NeoN [13], [14] and NeoFOAM [15], which build on Kokkos [16] and Ginkgo [17].

## III. Experimental Setup

### A. Machine

HoreKa 2 nodes each carry two AMD EPYC 9655 (Zen 5) processors, 96 cores each, for 192 physical cores per node. Simultaneous multithreading is available (384 logical CPUs) but is not used: every run binds to physical cores. The nodes are configured in NPS4 mode, *NUMA nodes per socket* 4, i.e. the memory controllers of each package are exposed as four separate NUMA domains rather than interleaved into a single one, giving 8 NUMA domains of 24 cores. The last-level cache is partitioned into 24 slices (one per core-complex die, CCD) of 8 cores and 32 MB each, 768 MB of L3 per node. Each node has 768 GB of DDR5-6000 ($\sim$ 1.15 TB/s theoretical bandwidth) and a 200 Gb/s network link, with 400 Gb/s shared per tray; the partition is a fully non-blocking island. The relevant topology hierarchy nests as: node $\rightarrow$ 2 packages $\rightarrow$ 8 NUMA domains (24 cores each) $\rightarrow$ 24 L3 slices (8 cores each) $\rightarrow$ 192 cores per node in total. All placement runs request exclusive nodes (`--exclusive`), and the NeoFOAM runs allocate all 192 cores of each node, so no run shares a node with another job. Fig. 1 illustrates the hardware hierarchy.

### B. Software and case

We use OpenFOAM v2606 (ESI), built with GCC 13.3.0 and OpenMPI 5.0.3. The job scripts set neither Open MPI MCA parameters nor a CPU frequency (`--cpu-freq`), so transport selection, clock and power management are the system defaults, and frequency and power were not monitored. The solver is `simpleFoam`, a steady-state incompressible RANS solver, with the $k$-$\omega$ SST turbulence model, using the `fvSolution.fixedIter` dictionary mandated by the hardware track rules: pressure by a GAMG cycle truncated at a fixed 12 iterations (`tolerance 0`, `relTol 0`), momentum and the turbulence quantities by a fixed-iteration Gauss–Seidel smooth solver.

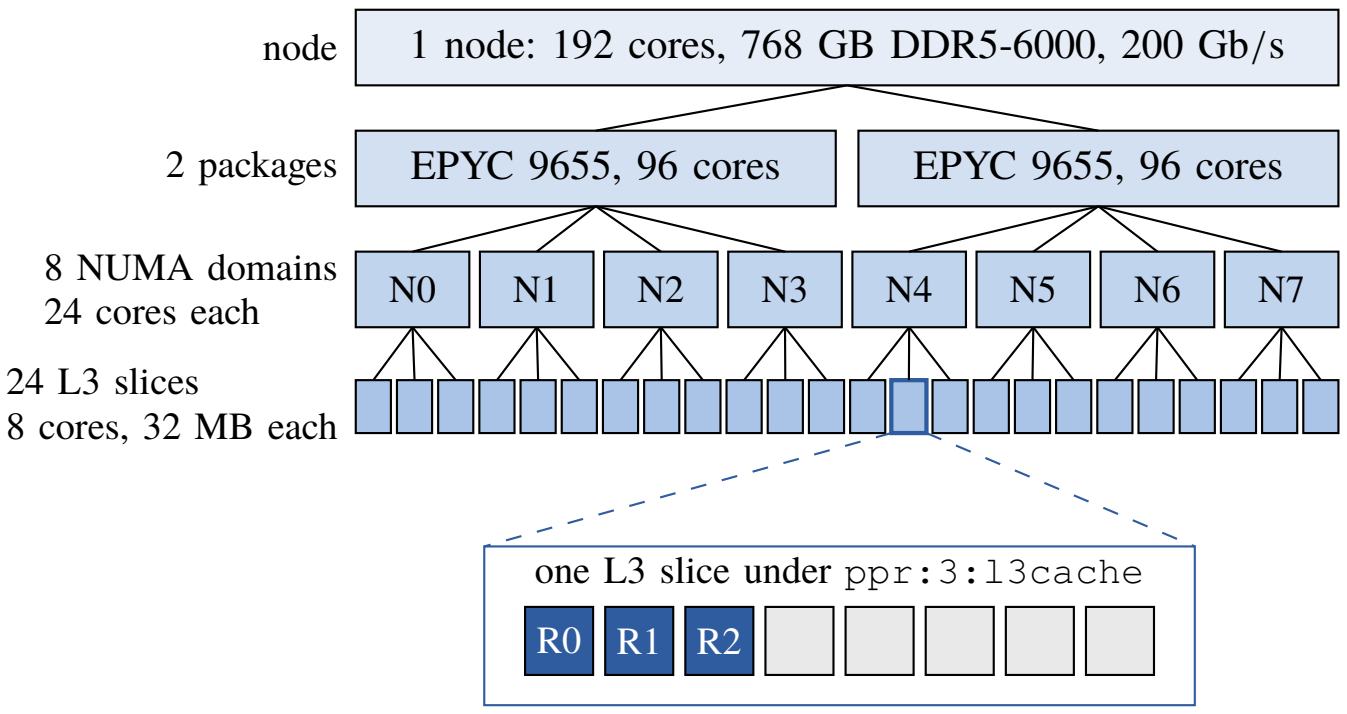

Fig. 1. Node topology of HoreKa 2 and the `l3` rank placement. Each node nests two packages, four NPS4 NUMA domains of 24 cores per package, and three L3 slices of 8 cores per NUMA domain, 24 slices of 32 MB in total.

Additionally, we test the NeoFOAM [15] solver `neoSimpleFoam`. NeoFOAM is a thin OpenFOAM-compatible application layer over NeoN [13], [14], a performance-portable CFD core in which every field operation is a Kokkos [16] parallel kernel dispatched to an executor selected at run time, serial, OpenMP or a GPU backend, and the linear algebra is delegated to Ginkgo [17]. The runs reported here use NeoFOAM against NeoN in the v0.3.0 version, Kokkos 5.0.2 on the OpenMP host backend and Ginkgo 2.0.0 (`ba5e660`), and compiled with the same GCC 13.3.0 and OpenMPI 5.0.3 as OpenFOAM. Preprocessing is the stock OpenFOAM chain (Appendix), run single-threaded and with the stock dictionaries, so both solvers begin from the same initial field at a given rank count and only the solver stage differs. The pressure equation is solved by a Ginkgo CG preconditioned with a scale-corrected V-cycle multigrid (up to six levels, PGM aggregation, Jacobi–Schwarz IR smoothers) to a relative tolerance of $10^{-2}$ on an L1-scaled residual, and momentum, $k$ and $\omega$ by PBiCGStab. Because the tolerance-based pressure solve departs from `fvSolution.fixedIter`, the `neoSimpleFoam` results adhere to the software track guidelines. Since Kokkos supplies shared-memory parallelism inside a rank, NeoFOAM also lets the MPI/OpenMP split be varied at constant total thread count, which we exploit in Section VI.

Two meshes of the `occDrivAer` geometry [18] are used: a coarse mesh of 65 M cells and a fine mesh of 236 M cells. Production runs execute 4000 iterations; placement calibration sweeps use 200 iterations.

## *C. Case automation*

Every run in this study, about 200 cases spanning two meshes, four rank placements, three decomposition strategies and node counts doubling from 1 to 128, was prepared, submitted and postprocessed by the benchmark scripts of the OHC-DATA repository [19]. Two scripts split the work: `benchmark.py` sets up and submits the runs, and `postprocess.py` harvests them into a submission; the hardware-track results of this paper are published there under `submissions/20260921_hkn2/`. Like their helper modules, both scripts use the Python standard library only, with no third-party modules, so they run with any Python 3 interpreter available on a typical login node.

The preparation, decomposition, execution and harvesting steps are described in the Appendix.

## *D. Throughput metric*

Following community and OHC convention [3], [5], throughput is reported as FVOPS, finite-volume operations per second, $n_{\text{cells}}/\Delta t$, where $\Delta t$ is the mean wall-clock time per iteration (dropping the first 20 samples to exclude one-off setup costs). We report MFVOPS ($10^6$ FVOPS) normalised per node, so that configurations with different rank counts per node remain directly comparable. Energy-to-solution is derived from the total thermal design power (TDP) of the CPUs of each node (here 800 W/node), multiplied by the node count and the wall-clock time, so it is proportional to node-hours. This follows the OHC convention and keeps the results comparable to the OHC contributions, but it excludes DRAM, network and idle power, and is therefore neutral to how many cores of a node are left idle.

## *E. Decomposition*

Two independent aspects of the decomposition vary in this study: the *coefficients* of a geometric partition, and the partitioning *method* itself.

The `hierarchical` method cuts the domain into $n_x \times n_y \times n_z$ boxes. The default heuristic of `benchmark.py` for choosing these coefficients aims for a cubic split in *index* space and does not account for the shape of the domain, which is strongly elongated: $120 \times 44 \times 20$ m, i.e. an aspect ratio of 6:2.2:1 ($x$:$y$:$z$, relative to the shortest side). Cutting each direction into a similar number of parts turns this elongated domain into flat subdomains: at 1920 ranks the default triplet $10 \times 12 \times 16$ yields subdomains of $12 \times 3.7 \times 1.25$ m, whereas the triplet minimising the cut area, $32 \times 12 \times 5$, yields near-cubic subdomains of $3.75 \times 3.7 \times 4$ m. Flat subdomains have more surface per volume, and hence more faces to exchange with their neighbours per owned cell. As an alternative to the default, an `optimal` search over all factorisations of the rank count picks the triplet minimising the cut area against the bounding box; this remains a `hierarchical` decomposition, only the coefficients change. We measure partition quality by the number of processor faces per owned cell, summed over all ranks, as reported by `decomposePar`, and define the *excess halo* of a decomposition as this number relative to that of the optimal triplet at the same rank count, interpolated log-linearly between neighbouring rank counts where no optimal run exists.

Separately, we evaluate OpenFOAM's `multiLevel` method with `scotch` graph partitioning applied once per hardware tier (Section V). This distinction is material for the challenge: the OHC entry is constrained to `hierarchical` decompositions, so all `multiLevel` results are a software-track or internal result and are reported separately.

TABLE I
The four benchmarked configurations. All fill or subsample the 192-core node; only `neo` is a distinct solver.

| Tag | Rk/ node | Mapping / notes |
| --- | --- | --- |
| `bench` | 192 | default, node fully packed |
| `numa12` | 96 | `ppr:12:numa`, 12 rk/NUMA |
| `l3` | 72 | `ppr:3:l3cache` + optimal decomp. |
| `neo` | 16× 12 | NeoFOAM, hybrid MPI+OpenMP |

### *F. Configurations*

We compare four configurations, summarised in Table I. Three are hardware-track rank placements of `simpleFoam`, all using the `hierarchical` decomposition: `bench` packs the node with 192 ranks at the default (one rank per core); `numa12` places 12 ranks per NUMA domain (96 ranks/node); and `l3` places 3 ranks per L3 slice (72 ranks/node) using `--map-by ppr:3:l3cache --bind-to core` and the `optimal` coefficients (Section III.E).

The fourth, `neo`, is a software-track configuration: NeoFOAM's `neoSimpleFoam` (NeoN/Kokkos + Ginkgo), run on a `hierarchical` decomposition as a hybrid of 16 MPI ranks × 12 OpenMP threads, filling all 192 cores of a node. Each rank is bound to 12 consecutive cores (`--map-by ppr:16:node:PE=12 --bind-to core`), i.e. one and a half L3 slices, and its threads are pinned with `OMP_PLACES=cores` and `OMP_PROC_BIND=spread`. Although it is a different solver, it is directly comparable, since the axis that matters, wall-clock per iteration on $N$ exclusive nodes, is common to all four.

The `l3` series and the fine-mesh `neo` series use the `optimal` coefficients. All other `hierarchical` series use the doubling sequence of `benchmark.py` (Appendix), which doubles one coefficient per node doubling in the order $x$, $y$, $z$: from $1 \times 1 \times 1$ for the coarse-mesh `neo` series (the default), from $12 \times 4 \times 4$ at 192 ranks for `bench` and the fine-mesh `numa12` series, and through $6 \times 4 \times 4$ at 96 ranks for the coarse-mesh `numa12` series. None of these start triplets was chosen with regard to the domain shape. On the coarse mesh their excess halo is at most 12% for `bench`, 19–50% for `numa12` and up to 32% for `neo`; on the fine mesh it is at most 22% for `bench` and `numa12`, and the fine-mesh `neo` runs use the optimal triplet. The placement sweeps of Section IV and the `hierarchical` series of Fig. 6 and Table III also use the default heuristic, with 10–54% excess halo.

## IV. Impact of Rank Placement

The following sections investigate the impact of the rank placement on the performance according to the rules of the hardware-track, i.e. only change the mapping of MPI ranks to the underlying hardware while keeping the hierarchical decomposition. To reduce total computational cost, we run a reduced number of iterations on the coarse mesh: 200 instead of the full 4000 SIMPLE iterations. While this will yield not fully converged fields, it is sufficient to investigate impact on the simulation run time. First we investigate how many ranks to put in each NUMA domain, next we sweep the same density over the L3 slices directly. Finally, we carry the three resulting placements out to 128 nodes under strong scaling.

### *A. NUMA mapping*

The NUMA placement study is a density sweep at fixed node count. The number of ranks placed in each of the eight NUMA domains is stepped from 2 to 24 in steps of two, thus from 16 to 192 ranks per node using `--map-by ppr:N:numa --bind-to core` MPI flags. The automation script is invoked once per node count with `--ranks-per-domain 2,4,6,8,10,12,14,16,18,20,22,24` and `--bind-object numa`, deriving both the total rank count and the NUMA mapping from the node topology (Appendix). The whole sweep is then repeated at 8, 10, 12 and 16 nodes.

The following general trends for the throughput measured in FVOPS per node can be seen in Fig. 2. Per-node throughput rises with increasing ranks per NUMA domain, however, increasing the rank density beyond 12 to 16 ranks per NUMA domain leads to sub-optimal throughput. Furthermore, the throughput is relatively constant for densities between 2 and 8 ranks per NUMA domain and increases substantially at 10 ranks per NUMA domain. This step coincides with a change in CCD occupancy, illustrated in Fig. 3. `ppr:N:numa` spreads ranks across the eight domains but packs them *within* a NUMA domain, and a domain is three L3 slices of 8 cores, so the first 8 ranks placed in a domain all land in one slice and the 9th opens a second. At 10 nodes the occupancy goes from 8+0+0 at 8 ranks per domain (6.78 MFVOPS/node) to 8+2+0 at 10 (8.50). The 25% throughput gain matches the 25% increase in ranks, so the step itself does not isolate an effect of placement. The plateau below it does: four times as many ranks within a single CCD add little throughput, which points to a resource shared within a CCD saturating, such as the L3 bandwidth or the link between the CCD and the I/O die. L3 capacity is an unlikely cause: the peak job memory reported by SLURM for these runs is about 3 GB per NUMA domain, some 30× the 96 MB of L3 per domain.

While the throughput per node is relatively independent of the number of total nodes up to 12 ranks per NUMA domain (a spread of at most 1.3 MFVOPS per node, 18%), the spread between highest and lowest throughput increases for higher densities to 3.0–4.7 MFVOPS per node (29–47%) from 14 ranks per NUMA domain onwards. At high rank densities, the per-node throughput therefore depends increasingly on the node count, and hence on the subdomain size and the communication pattern of the decomposition.

### *B. L3 cache mapping*

Next, we perform a sweep on 10 nodes that maps ranks to L3 slices instead of NUMA domains, using the `--map-by ppr:N:l3cache` MPI flag. Here, the density is stepped from 1 to 8 ranks per slice, i.e. 24 to 192 ranks per node. Eight ranks per L3 slice correspond to a fully packed node, so the sweep spans the whole occupancy range of the node (Fig. 4). Per-node throughput peaks at 3 ranks per L3 slice (72 ranks/

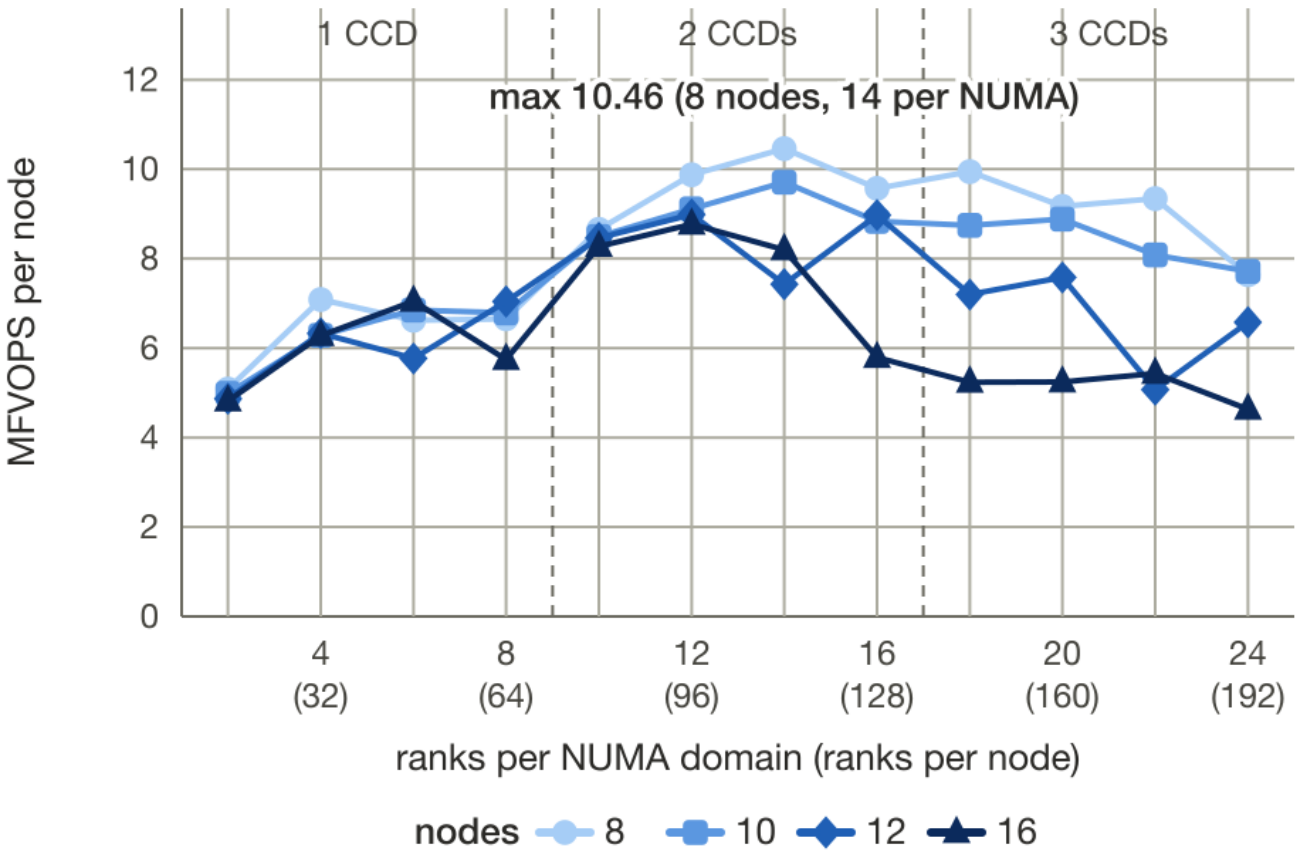

Fig. 2. Ranks-per-NUMA-domain sweep, coarse mesh, 200 iterations, at four node counts. Dashed rules mark the L3-slice boundaries a NUMA domain is packed across, and the region labels give the number of slices occupied.

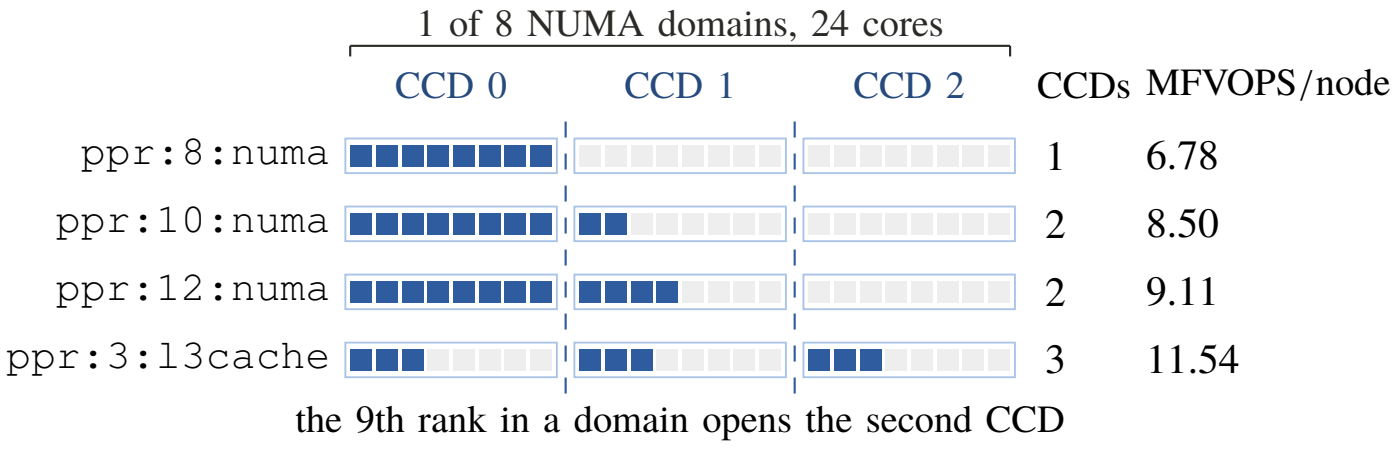

Fig. 3. How a placement fills one NUMA domain: 24 cores as three CCDs, each 8 cores around a 32 MB L3 slice. `ppr:N:numa` fills the cores of a domain in order, so ranks pack into one CCD before the next is touched; `ppr:3:l3cache` spreads over the CCDs instead. Filled squares carry a rank, empty ones idle. Every one of the node's 8 NUMA domains receives the same pattern.

node, 11.54 MFVOPS/node). Leaving 5 of every 8 cores idle thus improves the throughput by 50% compared to the fully packed node (192 ranks, 7.69 MFVOPS/node). When the rank density is increased further, the per-rank throughput falls monotonically: each additional rank shares the CCD's L3 and its link to the I/O die, so beyond three ranks per slice the extra ranks cost more in contention than they add in compute.

The two sweeps at 10 nodes also separate the effect of the rank count from that of the mapping. Reducing the rank count while keeping the ranks packed lifts the throughput from 7.69 MFVOPS/node at 192 ranks to at most 9.71 at 112 ranks (+26%); spreading the ranks over the L3 slices lifts the best result further, to 11.54 at 72 ranks (+19%). At equal rank counts, where both mappings use the identical `hierarchical` triplet, the mapping alone matters most on a sparsely populated node (Table II): +43% at 48 ranks/node, +9% at 96, and none from 144 ranks/node upwards, where both mappings occupy every CCD. The packed counterpart of the optimum, 72 ranks/node with `ppr:9:numa`, was not run, so the effect of the mapping at that point is not measured directly.

Both sweeps use the default decomposition heuristic, whose excess halo (Section III.E) varies across the sweep points. In the L3 sweep it ranges from +17% at 3 ranks per slice to +50% at 1, so the throughput optimum at 3 ranks per slice coincides with the lowest excess of the sweep. Likewise, the best `map-by numa` point at 10 nodes (14 ranks per domain) has the lowest excess of its sweep (+16%). The location of both optima is therefore partly a property of partition quality rather than of placement alone. The comparison of Fig. 3 is less affected, since its three `ppr:N:numa` points carry a similar excess of +24% to +26%.

TABLE II
Per-node throughput (MFVOPS/node) of the two mappings at equal rank counts, coarse mesh, 10 nodes, 200 iterations. Both mappings use the identical `hierarchical` triplet at each rank count.

| Rk/node | Triplet | `numa` | `l3cache` | Ratio |
| --- | --- | --- | --- | --- |
| 48 | $10 \times 6 \times 8$ | 6.85 | 9.80 | 1.43 |
| 96 | $10 \times 12 \times 8$ | 9.11 | 9.96 | 1.09 |
| 144 | $10 \times 12 \times 12$ | 8.74 | 8.63 | 0.99 |
| 192 | $10 \times 12 \times 16$ | 7.72 | 7.69 | 1.00 |

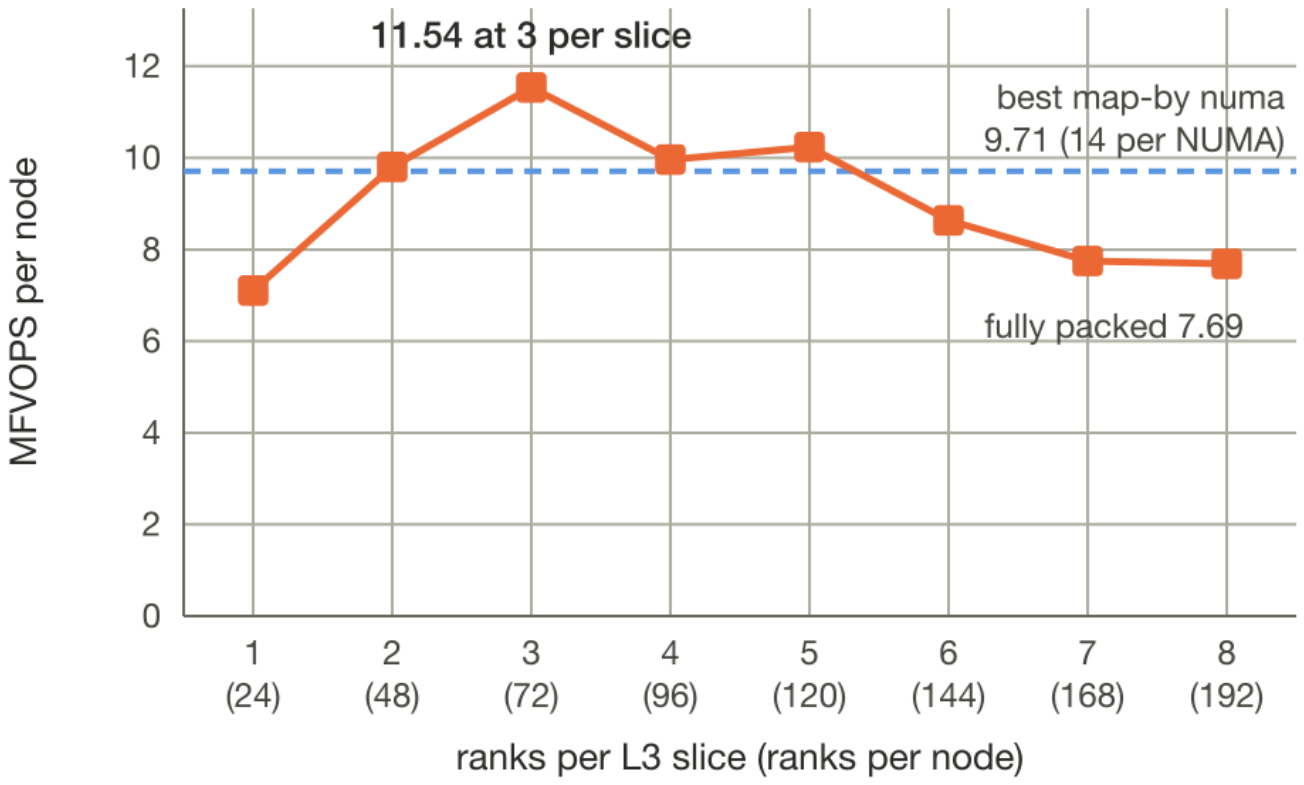

Fig. 4. Ranks-per-L3-slice sweep, coarse mesh, 10 nodes, 200 iterations. Per-node throughput peaks at 3 ranks per slice, 72 ranks/node, five of every eight cores idle, and beats full packing by 50%. The dashed line is the best `map-by numa` result at the same node count (9.71 MFVOPS/node at 14 ranks per NUMA domain, 112 ranks/node, Fig. 2), 16% below the L3 optimum.

## *C. Strong scaling*

The three different placement strategies that come out of the sweeps, the full node packing `bench`, `numa12` with 12 ranks per NUMA domain, and the best L3 slice mapping `l3` (Table I), are then used for a strong scaling study of full production runs over 4000 SIMPLE iterations on both the coarse and fine meshes, with node counts doubling from 1 up to the largest count run for each configuration: 32 nodes for `bench`, 64 for `numa12` and 128 for `l3`. The two placements with weaker throughput were not extended further: by 32 nodes `bench` had dropped to 19% parallel efficiency on the coarse mesh, and by 64 nodes `numa12` was slower than `l3` on both meshes.

Fig. 5 shows the average time per SIMPLE iteration (left) and the corresponding parallel efficiency (right). Parallel efficiency is normalised per configuration to the corresponding smallest node count. The placement advantage compounds under strong scaling (Fig. 5). The fully packed `bench` configuration achieves higher per-node throughput below $\sim 4$ nodes but loses efficiency from the first doubling and degrades rapidly beyond it. On the coarse mesh its parallel efficiency falls from 105% to 19% when scaling from 2 to 32 nodes. The `l3` configuration, by contrast, holds $\sim 100\%$ to 4 nodes and 80% at 8.

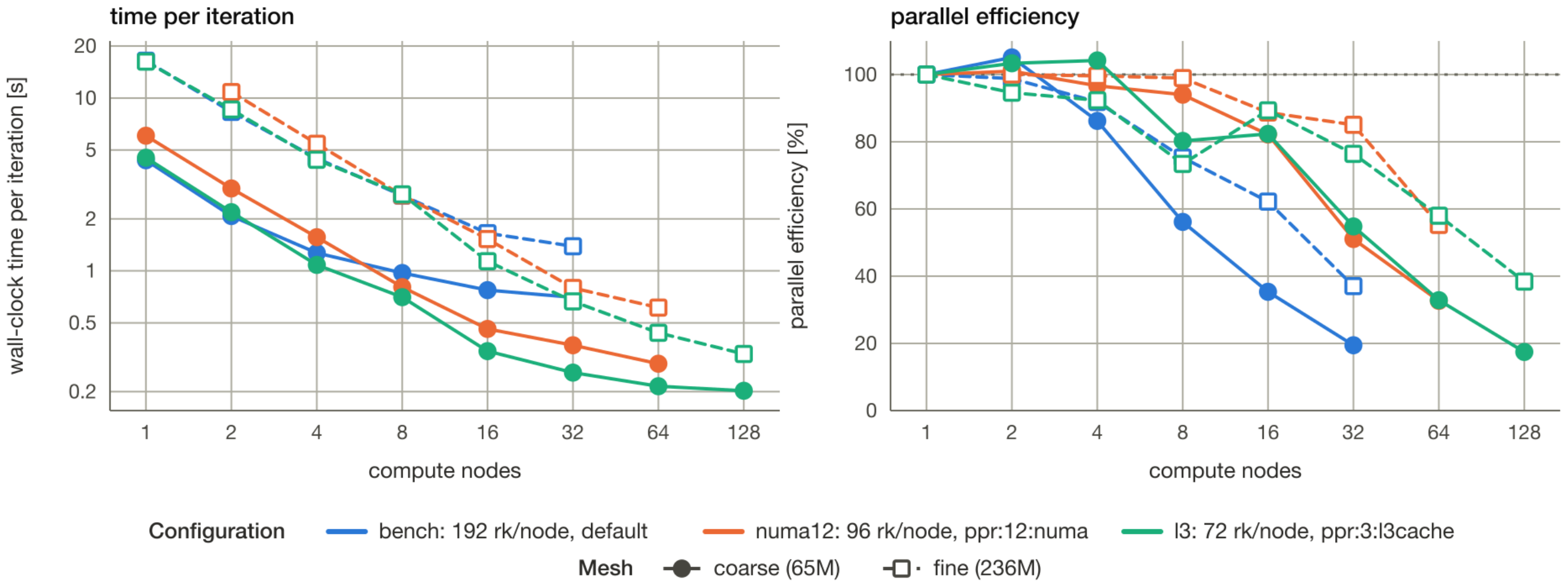

Fig. 5. Strong scaling of the three hardware-track placements, both meshes, `hierarchical` decomposition throughout. Left: wall-clock per iteration. Right: parallel efficiency relative to each configuration's smallest node count. Colour encodes placement, line style encodes mesh.

The crossover point where `bench` falls behind `l3` in terms of performance depends on the mesh size rather than on the node count. On the coarse mesh, `bench` is still faster at 2 nodes but `l3` is 17% faster at 4. On the fine mesh, the two are on par up to 8 nodes and `l3` is 45% faster at 16. With 192 ranks per node, both crossovers happen when the `bench` subdomains shrink from roughly 160 k to 80 k cells per rank (mesh cells divided by the number of ranks). The fine mesh is $3.6\times$ larger, so it reaches that subdomain size only at four times the node count. `l3` places 72 instead of 192 ranks on each node, i.e. $2.7\times$ more cells per rank, and therefore reaches the same subdomain size only at a correspondingly higher node count.

From 16 nodes onwards, `l3` is the fastest configuration on both meshes. At 32 nodes, the largest node count run for `bench`, `l3` is $2.73\times$ faster per iteration on the coarse mesh and $2.09\times$ on the fine. Against `numa12`, which reaches 64 nodes, the improvement is $1.35\times$ for the coarse and $1.40\times$ for the fine mesh. Part of this gap is due to partition quality: `numa12` carries 19–50% excess halo on the coarse mesh and up to 22% on the fine mesh, against none for `l3`.

Only `l3` was run at 128 nodes. Doubling from 64 to 128 nodes speeds up the coarse mesh by just 6% (17% parallel efficiency, 7.1 k cells per rank). The fine mesh still gains 33% (38% efficiency, 25.6 k cells per rank). The coarse 128-node point therefore marks the scaling limit of the best hardware-track configuration.

## V. Decomposition Method

The following section investigates the impact of the `multiLevel` decomposition method on performance. Since the hardware track requires the use of the `hierarchical` decomposition method, this study falls into the software track. The `hierarchical` decomposition method bisects the domain geometrically without accounting for mesh connectivity or machine topology. We therefore investigate how much of the apparent performance ceiling reported in Section IV is a property of the hardware and how much is an artefact of the hierarchical partition by comparing to partitioning which is aware of the hardware topology.

We use a recursive, level-based approach to decompose the domain. At the outermost level, the domain is partitioned according to the number of compute nodes. The subsequent levels partition according to the socket, the L3 slice and finally the cores of a slice (node/socket/cache/core). Ranks are placed with `--map-by ppr:N:l3cache`, so consecutive ranks share a slice, matching the nested subdomain numbering of `multiLevel`. Since each level uses `scotch` as the partitioning method, we refer to this strategy as `multiLevel scotch`.

Fig. 6 shows the performance for a run on ten nodes comparing the effect of different rank placements for hierarchical and multiLevel decomposition. While the hierarchical decomposition reaches peak performance at three ranks per L3 slice, at about 12 MFVOPS/node, the `multiLevel` approach yields consistently higher performance. Its performance increases monotonically up to eight ranks per L3 slice, reaching about 20 MFVOPS/node. Since the same nodes deliver 20 MFVOPS/node at full occupancy once only the partition changes, the plateau of the `hierarchical` runs in Section IV is not a memory-bandwidth limit of the node. The L3 optimum of Fig. 4 is therefore a joint property of placement and decomposition rather than of the hardware alone.

Inspection of the partition statistics for the `hierarchical` and `multiLevel` decompositions, shown in Table III, reveals a trade-off between load balance and communication volume. The **spread**, i.e., the imbalance in cells per rank, and **nb max**, the maximum number of processor patches of a rank, are worse for `multiLevel`. However, **halo** and **halo max**, the number of processor faces

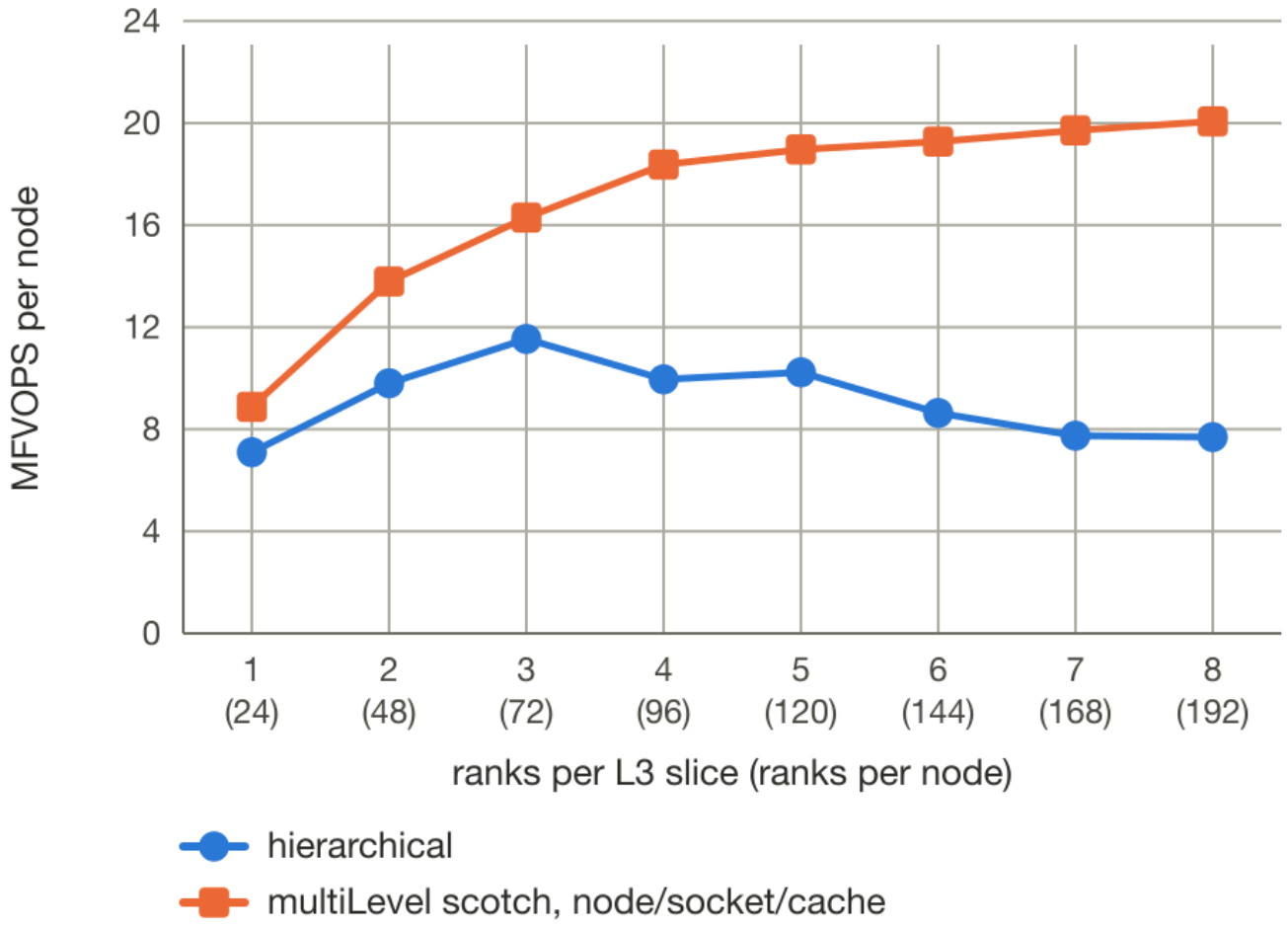

Fig. 6. Decomposition method at fixed placement and node count (10 nodes), coarse mesh. Only the mesh partitioning differs between series.

TABLE III
Partition quality from the `decomposePar` logs, coarse mesh, 10 nodes, default coefficients. Each cell is `hierarchical` with `multiLevel scotch` in parentheses. **spread** is (max − min) cells per rank over the mean; **nb** is the number of processor patches, i.e. distinct communication neighbours; **halo** is processor faces per owned cell, summed over all ranks (mean) and for the worst rank (max).

| Ranks | spread | nb max | halo | halo max |
| ---: | ---: | ---: | ---: | ---: |
| 240 | 0.00% (2.94%) | 20 (38) | 0.135 (0.063) | 1.01 (0.14) |
| 720 | 0.00% (4.51%) | 27 (53) | 0.178 (0.100) | 1.41 (0.21) |
| 960 | 0.01% (4.61%) | 29 (52) | 0.211 (0.113) | 1.86 (0.23) |
| 1440 | 0.02% (4.62%) | 28 (65) | 0.275 (0.132) | 2.23 (0.27) |
| 1920 | 0.04% (4.78%) | 33 (59) | 0.329 (0.148) | 2.39 (0.32) |

per owned cell, are significantly lower for the `multiLevel` decomposition.

Fig. 7 compares the `multiLevel` configuration, packed to all 192 cores of a node, with the best hardware-track placement (`l3`, 72 rk/node) over the full node range. This comparison changes both the decomposition and the placement. The `multiLevel` runs are fully packed because Fig. 6 shows full packing to be the fastest `multiLevel` placement at 10 nodes; at high node counts, where subdomains become small, a sparser placement may perform better but was not tested. The speed-up of `multiLevel` over `l3` is not constant: it is only 1.03–1.10× on 1 and 2 nodes, peaks at 1.87× at 8 nodes on the coarse mesh and at 1.75× at 32 nodes on the fine, and turns into a slowdown at 128 nodes. On both meshes the largest speed-up occurs at a similar subdomain size: 42 k cells per rank on the coarse mesh (8 nodes) and 38 k on the fine mesh (32 nodes), although the node counts differ by a factor of four. As for the rank placements in Section IV, the number of cells per rank rather than the node count determines where the effect is largest.

The `multiLevel` decomposition reaches its scaling limit at 64 nodes on both meshes, 0.191 s per iteration on the coarse and 0.275 s on the fine, and is slower beyond it: 0.288 s and 0.352 s at 128 nodes while `l3` is still improving there. The cause is the dense packing that produces the gain in the first place: at 192 rk/node `multiLevel` spreads the coarse mesh over 24,576 ranks at 128 nodes, 2,645 cells each, against 9,216 ranks and 7.1 k cells for `l3`. For this case `multiLevel scotch` is therefore the better choice only up to $\sim$ 64 nodes. A combination of `scotch` and `simple` partitioned levels for `multiLevel` might improve the scaling further, but was not tested within this work.

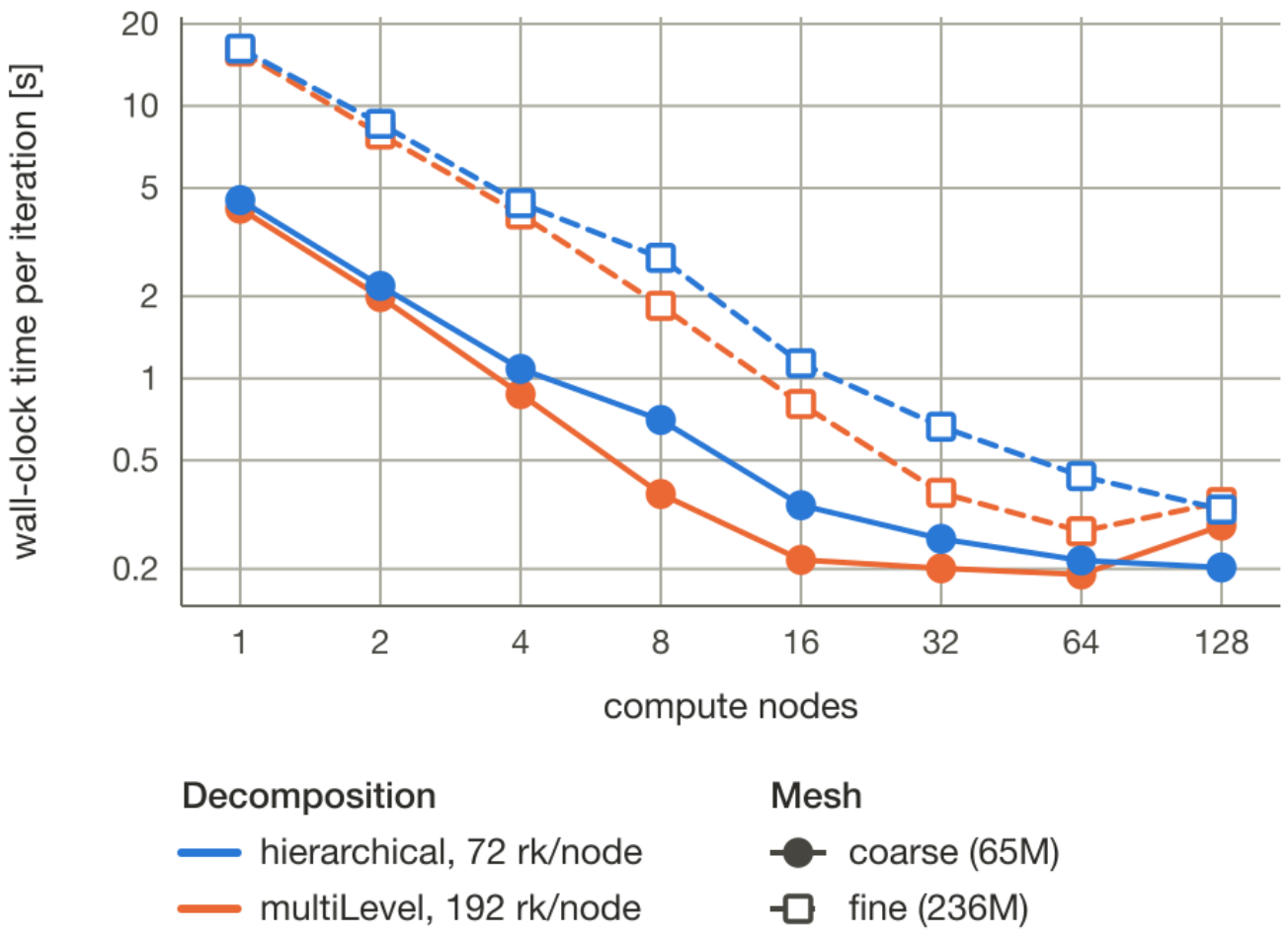

Fig. 7. Strong scaling of the `multiLevel scotch` configuration at 192 rk/node against the best hardware-track placement (`l3`, `hierarchical`, 72 rk/node), both meshes, wall-clock per iteration. Colour encodes the decomposition, line style the mesh. Complete runs only, to 128 nodes.

## VI. NeoFOAM: A Performance-Portable Solver

NeoFOAM (`neoSimpleFoam`) [15] reimplements the SIMPLE algorithm using the performance-portable NeoN [13] backend to assemble the linear systems and the Ginkgo linear solver library to solve. This investigation focuses on hybrid MPI ranks and OpenMP threads execution. All NeoFOAM results reported here fill the node and use the `hierarchical` decomposition method in the `neo` configuration (Table I). On the coarse mesh these runs use the default coefficient heuristic, with up to 32% excess halo over the optimal triplet used by `l3` (Section III.E), which disadvantages NeoFOAM in the comparisons below; the fine-mesh runs use the optimal triplet.

To find the optimal split between MPI ranks and OpenMP threads, we swept the number of threads per rank at a fixed 10 nodes, always filling the node (ranks × threads = 192). The sweep shows a broad minimum at 12 threads/rank (16 ranks/node): 0.468 s/iteration, against 0.595 s at the pure-MPI end and 1.139 s at the single-rank/192-thread end (Fig. 8).

Compared with the untuned, fully packed `bench` configuration, NeoFOAM uses the same decomposition and node occupancy but replaces 192 single-threaded MPI ranks with 16 ranks and 12 OpenMP threads each. NeoFOAM performs similarly on one node and increasingly outperforms `bench` with scale, reaching 2.18× the performance on the coarse mesh and 1.90× on the fine mesh at 32 nodes.

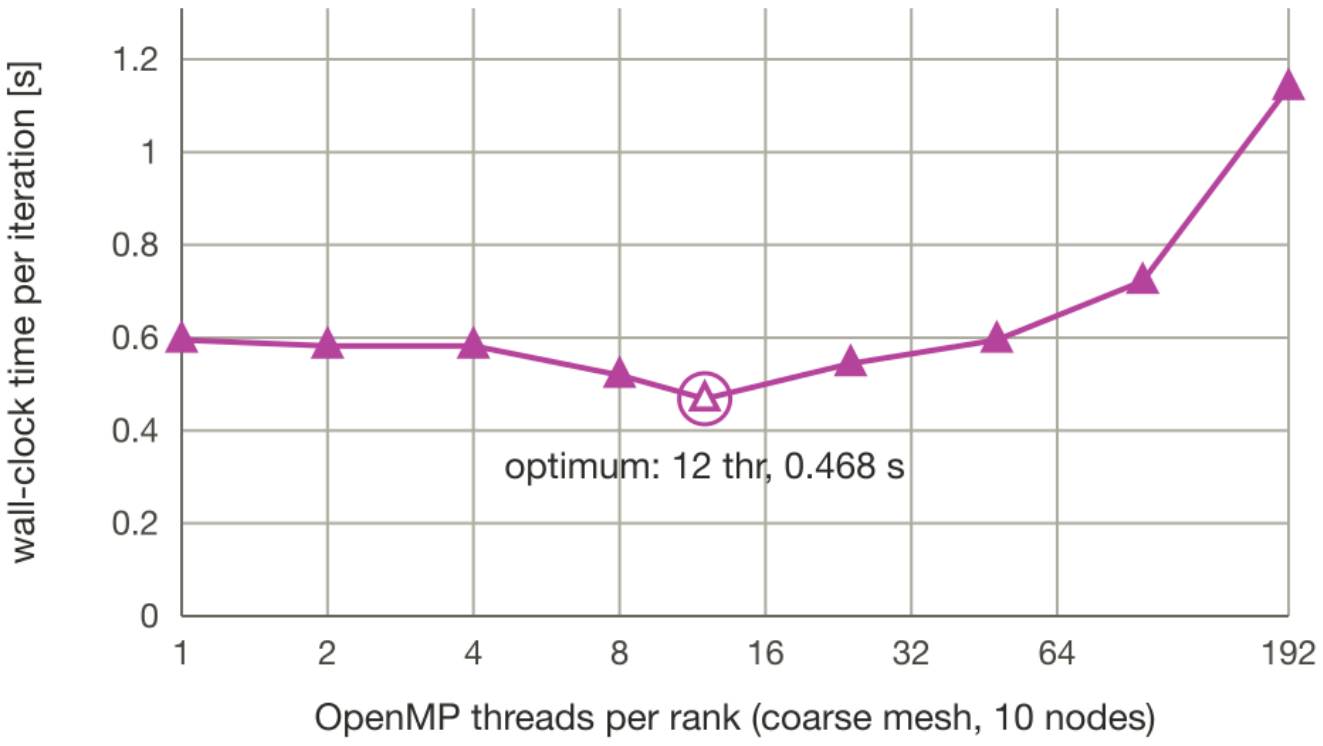

Fig. 8. NeoFOAM thread split: wall-clock per iteration against OpenMP threads per rank, coarse mesh, at a fixed 10 nodes with the node always full (ranks × threads = 192).

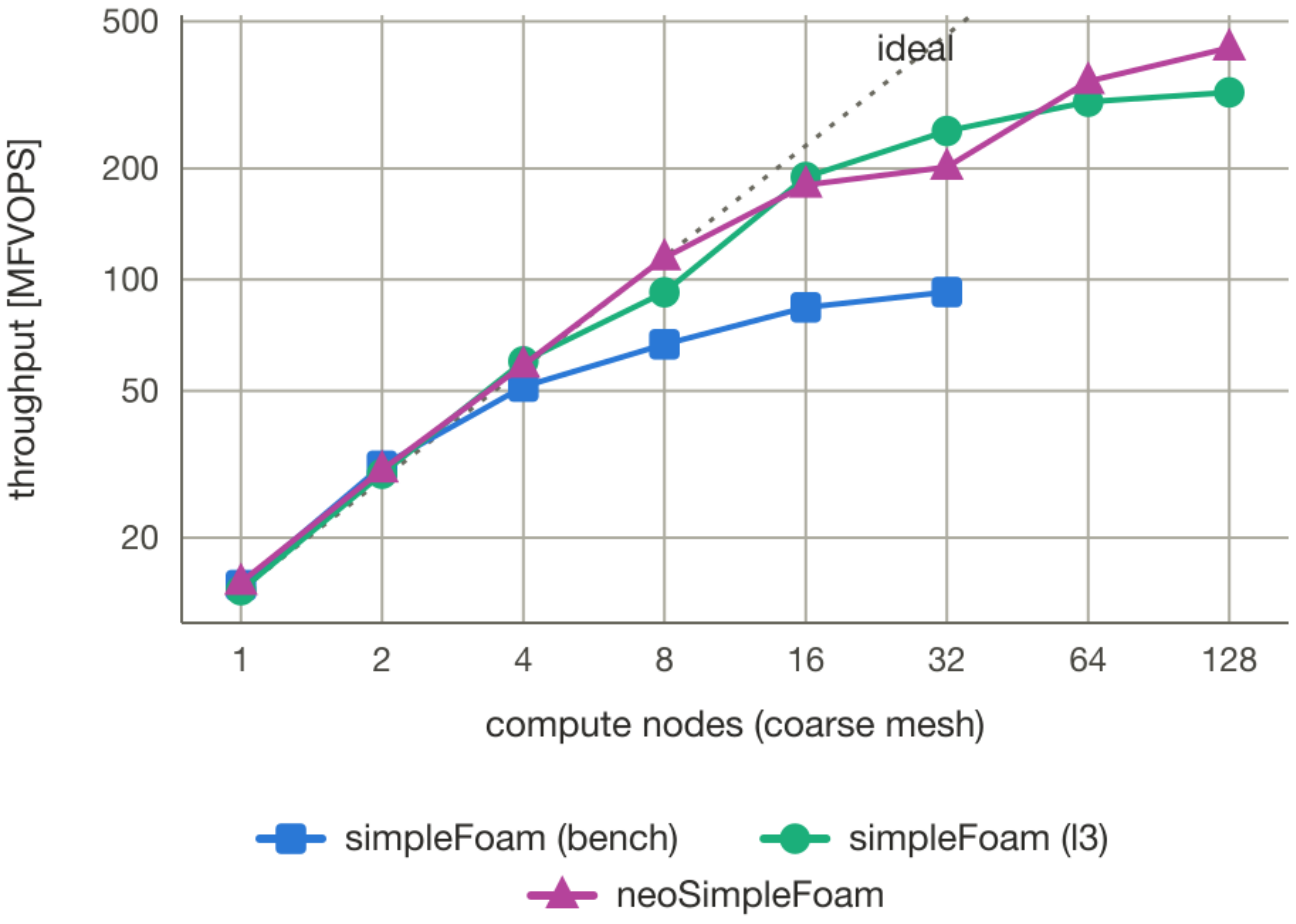

Fig. 9. Throughput against node count, `neoSimpleFoam` against the best hardware-track (`l3`) and untuned packed (`bench`) `simpleFoam` configurations, coarse mesh, with an ideal-scaling guide.

The advantage is primarily due to improved parallel efficiency. At 32 nodes, NeoFOAM retains 42% of ideal scaling on the coarse mesh and 78% on the fine mesh, compared with 19% and 37% for `bench`, respectively. `bench` reaches 92.5 MFVOPS on the coarse mesh and does not scale beyond 32 nodes, whereas NeoFOAM reaches 201.6 MFVOPS at 32 nodes and 424.7 MFVOPS at 128 nodes.

Compared with the best `simpleFoam` configuration under hardware-track rules (`l3`), NeoFOAM shows comparable performance up to 16 nodes and outperforms it from 64 nodes onwards (Table IV, Fig. 9). At 64–128 nodes, `l3` improves by only 6% on the coarse mesh, from 302.9 to 321.6 MFVOPS, while NeoFOAM improves by 23%, from 344.4 to 424.7 MFVOPS, yielding a 1.32× advantage. The fine mesh shows the same crossover and reaches a 1.31× advantage at 128 nodes.

TABLE IV
NeoFOAM speed-up over two `simpleFoam` baselines at each node count: the best hardware-track placement (`l3`) and the untuned packed one (`bench`). Values $> 1$ favour NeoFOAM. `bench` was not run beyond 32 nodes.

| vs | nodes | 4 | 8 | 16 | 32 | 64 | 128 |
|---|---|---|---|---|---|---|---|
| `l3` | coarse | 0.98 | 1.24 | 0.95 | 0.80 | 1.14 | 1.32 |
| `l3` | fine | 0.98 | 0.99 | 0.91 | 0.91 | 1.10 | 1.31 |
| `bench` | coarse | 1.14 | 1.71 | 2.14 | 2.18 | – | – |
| `bench` | fine | 0.99 | 0.98 | 1.32 | 1.90 | – | – |

## VII. Time and Energy to Solution

Fig. 10 places our sweeps against all hardware-track submissions to the first two rounds of the challenge [3], OHC-1 and OHC-2, as collected in the OHC-DATA repository [19]. As energy is TDP-derived (Section III.D), the energy differences below are differences in node-hours. The optimisation improves the energy efficiency by moving the whole time–energy curve down and to the left. On the coarse mesh (Fig. 10, left) the unoptimised (packed, default-placement) sweep reaches its minimum at 0.78 h for 20.0 kWh at 32 nodes, while the L3-optimised sweep reaches 0.23 h for 23.1 kWh at 128 nodes and is cheaper in energy at every matched time. `neoSimpleFoam` moves the curve further in both directions at once: 0.17 h for 17.4 kWh at 128 nodes, 1.33× faster than the best hardware-track `simpleFoam` configuration for 25% less energy, and quicker than every submission in the coarse dataset, whose fastest entry takes 0.30 h (for 9.6 kWh).

The fine mesh (Fig. 10, right) reproduces the pattern. The unoptimised sweep stops at 1.54 h for 39.5 kWh at 32 nodes; the L3-optimised sweep extends to 0.37 h for 37.8 kWh at 128 nodes, and `neoSimpleFoam` improves further, to 0.28 h for 28.6 kWh, 1.3× faster than the best hardware-track `simpleFoam` configuration with 25% less energy. From 64 nodes upwards every NeoFOAM point sits below and to the left of the `simpleFoam` point at the same node count, which is the same trend Fig. 9 shows on the coarse mesh.

## VIII. Conclusion

For the `occDrivAer` case on HoreKa 2, the number of MPI ranks per node and their placement are the dominant tunable parameters under hardware-track rules. Running fewer ranks, spread over the L3 cache slices, and deliberately leaving cores idle yields 1.3–1.4× more throughput than 96 ranks per node packed by NUMA domain, partly due to better partition quality, and converts a strong-scaling curve that degrades immediately into one that holds efficiency to 4–8 nodes. At equal rank counts, the placement alone contributes up to 43% on a sparsely populated node and nothing near full occupancy. The apparent throughput ceiling under geometric decomposition is largely a partitioning artefact: a `multiLevel scotch` decomposition recovers 74% more throughput on fully packed nodes. NeoFOAM, a performance-portable hybrid solver, performs comparably, within about 25%, to the best hardware-track `simpleFoam` configuration across the mid-range and leads by $\sim 1.3\times$ at 128 nodes, where it still has remaining scaling potential that `simpleFoam` does not. Together, these results place several configurations on the OHC time- and energy-to-solution Pareto front and identify combining graph decomposition with a performance-portable solver as a promising direction for future work.

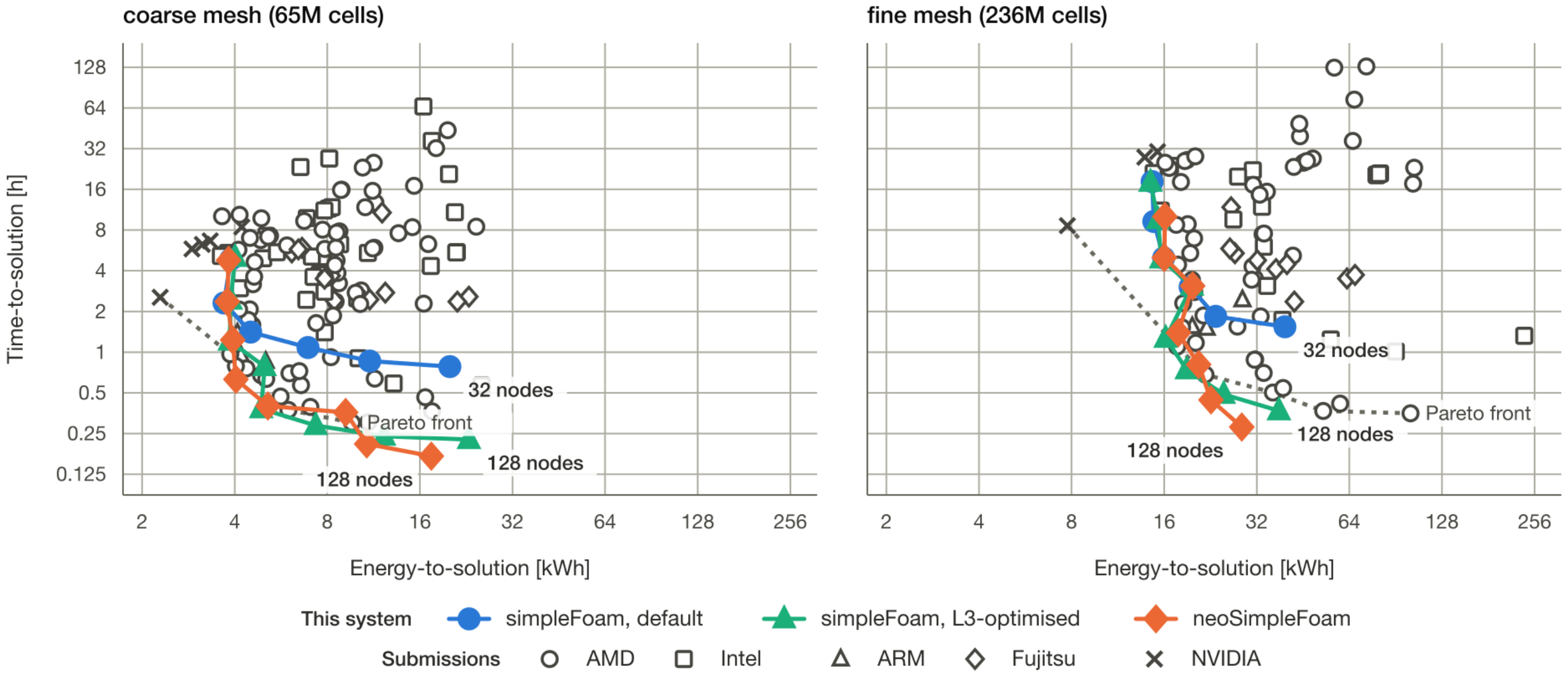

Fig. 10. Time- vs energy-to-solution against every OHC hardware-track submission (122 on the coarse mesh, 85 on the fine), with the software-track `neoSimpleFoam` sweeps overlaid. Left: coarse mesh. Right: fine mesh. The dotted line is the Pareto front over the submissions, and the label on each sweep gives its largest node count. Energy is TDP-derived at 800 W/node and therefore proportional to node-hours.

These results have limitations. Every configuration was measured in a single run, energy is derived from the CPU TDP rather than measured, and the placement sweeps use hierarchical decompositions of varying partition quality, which affects where their optima lie. Repeating the sweeps with interface-minimising coefficients, adding a packed control at 72 ranks per node, and measuring power directly would settle these points.

## Appendix: Case Automation

**Preparation.** Run from inside a case directory, `benchmark.py` uses that case as the source, otherwise it downloads the upstream `occDrivAer` case and records it in a manifest against which every run copy is later checked (see *Harvesting*). Given a set of meshes and rank counts, `benchmark.py` downloads and extracts the requested `polyMesh` resolutions from the Zenodo record once, then builds one self-contained case copy per (mesh, rank count) combination under `<workspace>/runs/<mesh>/<nCores>/`, with the mesh symlinked to the shared copy so that a full sweep requires no additional storage. Into each copy it writes the rank count and the decomposition into `system/include/caseDefinition`, renders a site-specific SLURM script from a user-supplied template, and, with `--submit`, queues it. Rank counts may be given directly (`--ncores`), as nodes × ranks-per-node, or, for the placement study, as ranks per hardware domain: `--ranks-per-domain 1,2,3,4,5,6,7,8` with `--bind-object l3cache` places 1 to 8 ranks on each L3 slice, deriving both the total rank count and the matching `--map-by ppr:N:l3cache` mapping from the node topology, which is detected on first use and stored in the workspace. A `--total-ranks` mode inverts this, holding the rank count (and therefore the decomposition and the cells per rank) fixed while the ranks spread over a varying number of nodes.

**Decomposition.** Three strategies are used here. `hierarchical-doubling`, the default, doubles the number of subdomains along x, y and z in turn ($1 \times 1 \times 1$, $2 \times 1 \times 1$, $2 \times 2 \times 1$, $2 \times 2 \times 2$, ...), optionally from a user-given start triplet; rank counts this sequence cannot reach fall back to the most balanced factorisation of the rank count. `hierarchical-optimal` searches all factorisations of the rank count and picks the triplet minimising inter-subdomain interface area against the `blockMeshDict` bounding box; `multilevel-scotch` (the `multiLevel scotch` decomposition of Section V) delegates to a companion module, `decompositionPlugin.py`, which emits a `multiLevel` dictionary with one `scotch` [11] cut per hardware tier (node, socket, L3 slice and core). The plugin is imported optionally, so `benchmark.py` also works without it.

**Execution.** Each prepared case is run by the unmodified `Allrun` script shipped with the OHC case, which executes `decomposePar`, `restore0Dir`, `renumberMesh`, `potentialFoam`, `applyBoundaryLayer` and finally the solver, each into a numbered log under `logFiles/`. Importantly, the rank placement is *not* encoded in the case: the batch script exports `OMPI_FLAGS`, which `Allrun` passes through to `mpirun`. The same case files therefore run under every placement tested here. Runs that differ only in placement therefore use identical case files, so any difference in their performance is due to the placement alone.

**Harvesting.** `postprocess.py` reads the workspace back and emits one submission file per mesh: by default a YAML document following the data model of the OHC result spreadsheets, and with `--format json` the flat records that the OHC-DATA `submissions/` directory accepts and validates. It also compares every run copy with the case manifest, ignoring only what `benchmark.py` itself writes, such as the rank count and decomposition, so a run that departs from the upstream case cannot pass as a hardware-track result. From the logs it derives the per-stage preprocessing time, total wall-clock, mean wall-clock per iteration, node and core counts, decomposition and renumbering method, OpenFOAM build string, and the force coefficients averaged over a trailing window. Information that cannot be derived from the logs, such as the participant, the hardware description and the node TDP, is supplied through a metadata file, for which a template is written on first use. Incomplete runs are reported as partial rather than silently dropped, which is what allows a queue-limited 4000-iteration run to be distinguished from a converged one in the figures.

## Acknowledgment

The author gratefully acknowledges the computing time made available on the high-performance computer HoreKa 2 at the National High-Performance Computing Center NHR@KIT. This center is jointly supported by the Federal Ministry of Research, Technology and Space and the state governments participating in the National High-Performance Computing (NHR) joint funding program (https://go-nhr.de/our-partners).